\documentclass[%
 aip,
 amsmath,amssymb,
 reprint,%
]{revtex4-1}

\usepackage{graphicx}
\usepackage{dcolumn}
\usepackage{bm}
\usepackage{amsmath}
\usepackage[utf8]{inputenc}
\usepackage[T1]{fontenc}
\usepackage{mathptmx}
\usepackage{etoolbox}
\usepackage{xr}
\usepackage{hyperref}
\makeatletter
\def\@email#1#2{%
 \endgroup
 \patchcmd{\titleblock@produce}
  {\frontmatter@RRAPformat}
  {\frontmatter@RRAPformat{\produce@RRAP{*#1\href{mailto:#2}{#2}}}\frontmatter@RRAPformat}
  {}{}
}%
\newcommand{\gesn}{Ge$_{1-x}$Sn$_x$ }
\newcommand{\gesnn}{Ge$_{1-x}$Sn$_x$}

\makeatother
\begin{document}
\preprint{AIP/123-QED}

\title{Atomistic Origins of Band-Gap Evolution in GeSn Alloys from Many-Body Calculations}
\author{Adway Gupta}
\thanks{These authors contributed equally to this work as co-first authors}
\affiliation{Department of Physics, Arizona State University}
\affiliation{Molecular Foundry, Lawrence Berkeley National Lab, Berkeley, California 94720, United States}
\author{Cody L. Milne}
\thanks{These authors contributed equally to this work as co-first authors}
\author{Arunima K. Singh*}
\affiliation{Department of Physics, Arizona State University}
\email{arunimasingh@asu.edu}
\date{\today}

\begin{abstract}
Germanium-tin (GeSn) alloys have emerged as a compelling group IV material system for Si-compatible optoelectronic applications, owing to their tunable direct band gap and compatibility with existing complementary metal-oxide-semiconductor (CMOS) platforms. However, standard ground-state density functional theory (DFT) methods fail to correctly describe the electronic structure of even elemental Ge, necessitating the use of more computationally demanding many-body excited-state approaches. Moreover, a rigorous determination of the electronic structure requires that the underlying atomic structures be accurately resolved at the outset, since errors in geometry and atomic configuration propagate directly into band structure predictions. In this work, we present a systematic first-principles investigation of the structural and electronic properties of GeSn alloys across the full composition range ($x$=0-1). The cluster expansion (CE) methodology was employed to generate approximately 200 symmetry-distinct GeSn structures from which 17 ground-state configurations were identified. Their electronic band structures were computed using many-body perturbation theory, $GW$ method, with careful benchmarking of pseudopotentials against the experimental band structures and lattice constants of elemental Ge and $\alpha$-Sn, achieving a small deviation for the band gaps, and a less than 1\% deviation for lattice constants. The optimized computational scheme, when applied to all the ground state structures, correctly reproduces the indirect-to-direct band gap transition at low Sn concentrations and provides quantitative band gap values spanning the full composition range. Notably, our calculations offer a structural rationalization of the recently reported finite band gap observed in GeSn alloys at an elevated Sn fraction of 33\%, attributing this behavior to the relative distribution of Ge and Sn atoms within the alloy. Our results provide atomistically resolved insight into the electronic structure of GeSn alloys and contribute towards closing the persistent discrepancy between theoretical predictions and experimental observations, particularly at higher Sn concentrations.

\end{abstract}

\maketitle

\section{Introduction}
The pursuit of optoelectronic technologies compatible with silicon (Si) based complementary metal-oxide-semiconductor (CMOS) architectures has been severely hindered by the indirect nature of the band gap in Si. Photoemission via electron-hole recombination across an indirect band gap requires phonon-assisted processes, which introduce excess heating and reduces device efficiency. This limitation has motivated exploration of heavier group IV elements germanium (Ge) and tin ($\alpha$-Sn) and their alloys.

Ge is a semiconductor with an indirect band gap of 0.65 eV \cite{Zanatta2019revisiting}, with the valence band maximum (VBM) and conduction band minimum (CBM) located at the $\Gamma$ and $L$ wavevectors, respectively. Its direct gap at the $\Gamma$ valley lies only slightly higher at 0.77 eV \cite{Zanatta2019revisiting}, yielding a comparatively small indirect-to-direct gap difference of $E_g^{\Gamma\text{-}\Gamma} - E_g^{\Gamma\text{-}L} = 0.12$ eV, which is an improvement over Si ($E_g^{\Gamma\text{-}\Gamma} - E_g^{\Gamma\text{-}X}= 0.4$ eV).\cite{bludau1974temperature} Nevertheless, Ge remains an indirect gap material and therefore an inefficient choice for active optoelectronic devices. On the other hand, $\alpha$-Sn is a zero-gap semimetal with an inverted band structure, i.e., $E_g^{\Gamma\text{-}\Gamma} < 0$, rendering it unsuitable for photonic applications that demand a finite band gap. Thus, a compelling strategy to reconcile the characteristics of Ge and Sn is alloying Ge with Sn to form germanium-tin (GeSn) alloys. 

\begin{figure}
    \centering
    \includegraphics[width=\linewidth]{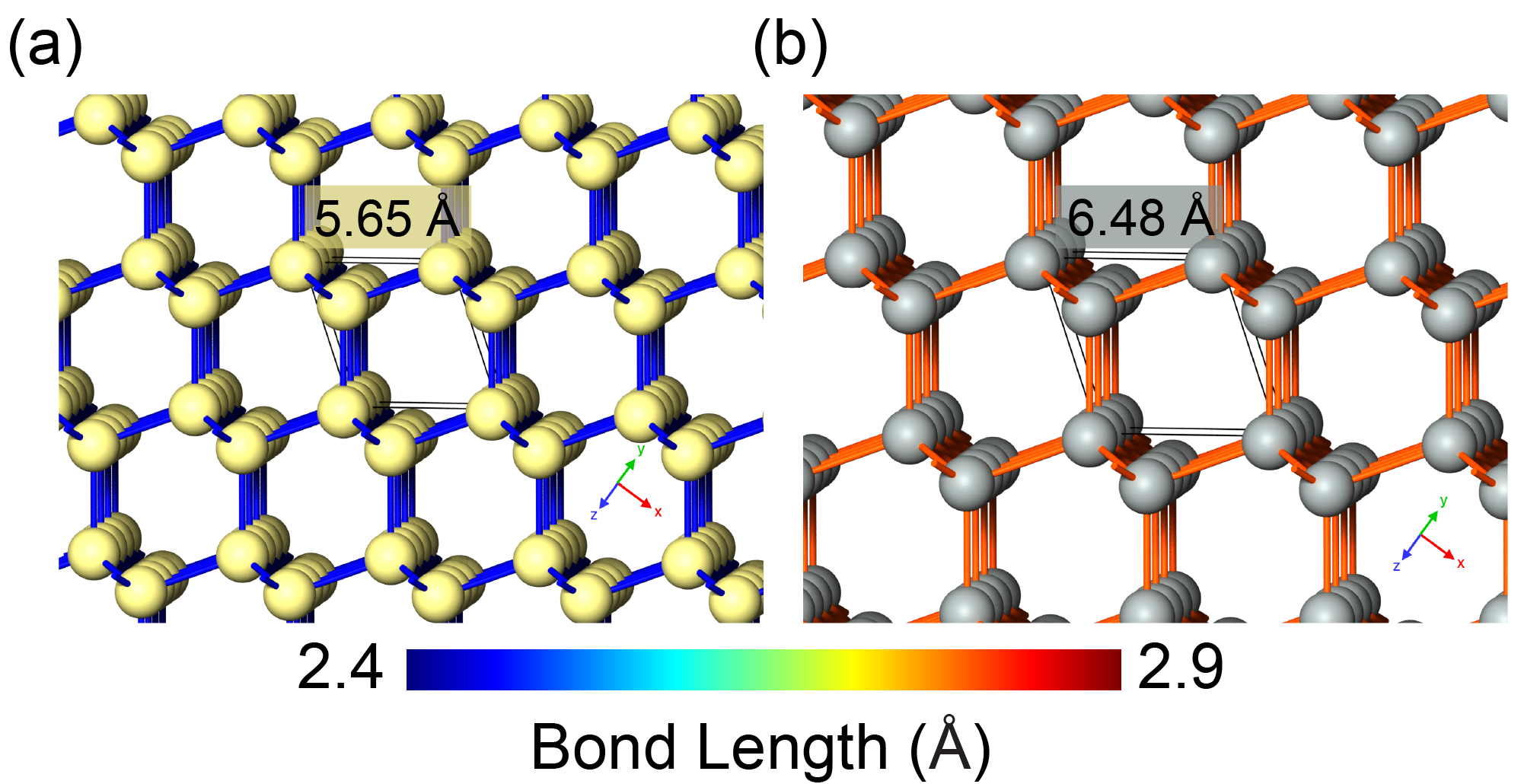}
    \caption{(a) and (b) shows the structure of Ge and $\alpha$-Sn respectively along the same projection. The primitive unit cell, conventional cell lattice constants, and bond lengths (as color bars) are indicated to show the lattice mismatch.}
    \label{fig:intro}
\end{figure}

By tuning the Sn composition, GeSn band gap can be driven through a continuous indirect-to-direct transition, yielding a finite, direct band gap that is highly attractive for light-emitting applications \cite{Ghetmiri2014b,Wirths_2015,Gupta2013, Wegscheider1990}. Crucially, \gesn can be epitaxially grown on Si wafers \cite{Wirths_2015}, offering a viable route to large-scale integration of direct-gap group-IV photonic materials with existing CMOS platforms. However, the high lattice mismatch ($\sim15\%$) between Ge ($\sim$5.65 \AA\cite{Hom1975}) and Sn ($\sim$6.48 \AA\cite{Thewlis1954}), shown in \autoref{fig:intro}(a) and (b) respectively, leads to very low solubility of Sn in Ge at higher concentrations \cite{Olesinski1984}, limiting the alloy's range of operation.

\par As a result, exploration of \gesn alloys, especially at higher $x$, has been an area of extreme interest. Previous experimental studies have been able to synthesize \gesn with Sn-fractions up to $x=0.33$\cite{Xu2019, Doherty2020, Hunter2023, Gunder2024} and have shown a transition from indirect-to-direct gap at fairly small Sn fractions ($\sim$ 7\%) \cite{Chen2011, Grzybowski2012, Jiang2014, Onufrijevs2020}. With increasing concentrations of Sn, the band gaps fall to zero. \cite{Hunter2023,Gunder2024}. Meanwhile, theoretical studies encounter the challenges characteristic of multinary systems, i.e. the trade-off between physical and electronic structure accuracy. Inexpensive methods to estimate the crystal structures like the Virtual Crystal Approximation (VCA) have been coupled with accurate electronic structure methods, most notably hybrid and $GW$ approaches \cite{Mader1989,Dutt2013,Gupta2013, Attiaoui2014}. However, this has led to inadequate configuration sampling. On the other hand, structure generation methods employing explicit disorder treatments such as Special Quasirandom Structures (SQS) with large unit cells have improved structural realism at the expense of electronic-structure accuracy, with most studies relying on density functional theory (DFT) using modified pseudopotentials or explicit Hubbard-U corrections\cite{Eckhardt2014, Huang2015, Freitas2016, Polak2017, ODonnell2021, Scharoch2021, Karthikeyan2024}. While these methods have seen reasonable experimental agreement regarding the indirect-direct bandgap transition, the experimentally observed finite bandgaps at high $x$\cite{Xu2019,Hunter2023,Gunder2024} have been much more challenging to explain\cite{Doherty2020}, since many studies predict this transition near $x=0.25$\cite{Moontragoon2007, Huang2015, Freitas2016, Polak2017, ODonnell2021}. DFT methods already incorrectly predict a zero band gap for elemental Ge, while different degrees of localization of the Ge and Sn $d$-orbitals and differences in the orbital hybridization in the alloys affect the accuracy of more advanced methods, especially at higher Sn\% \cite{Doherty2020}.

In this study, we bridge the gap between the two directions, i.e., simultaneously developing a rigorous connection between the structure and electronic structure of \gesn alloys. We first compute the lattice, electronic, and phonon properties of elemental Ge and Sn and benchmark them against experimental values, thereby establishing optimal choices for DFT+$GW$ computational parameters such as atomic pseudopotentials and total number of bands. Then, employing the cluster expansion (CE) method as implemented in the Alloy Theoretic Automated Toolkit (ATAT), we generated 200 structures of \gesn in the complete $x =0-1$ range and obtained 17 ground state structures which exhibit low formation energies. The calculated phonon spectra of all 17 structures contain no imaginary frequencies, confirming their dynamical stability. Our G$_0$W$_0$ computed electronic structures of selected ground state structures confirm the anomalous existence of a finite alloy bandgap (0.13 eV) at an elevated Sn\% (x=0.33), in line with recent experimental evidence from Xu \textit{et al}\cite{Xu2019} which finds a 0.15 eV gap at 32\% Sn. We explain the origin of this finite bandgap by comparing the $x=0.33$ ground state alloy structure against another alloy structure at the same concentration, and find that local bonding around Ge and Sn alloys in \gesn plays a key role in its electronic properties. Our work thus provides a rigorous first-principles route linking alloy structure to its vibrational and electronic properties, and further demonstrates that local atomic ordering, rather than composition alone, governs the properties of \gesn systems. Together, these findings establish an atomistically informed predictive framework for engineering GeSn and related group-IV alloys for targeted optoelectronic applications. 

     
\section{Methods}\label{sec:methods}

\subsection{Computational Details}
All the DFT calculations reported in this study were performed using the Projector Augmented Wave (PAW)\cite{Blochl1994} method as implemented in the Vienna Ab-initio Simulation Package (VASP)\cite{Kresse1,Kresse2,Kresse3,Kresse4,Kresse5}. To determine structural energies and relaxed crystal structures of each configuration for fitting the cluster expansion Hamiltonian, the Perdew--Burke--Ernzerhof (PBE)\cite{Perdew19, Perdew20} exchange correlation functional was used. For structural relaxation of each configuration, we used a plane-wave basis set with an energy cutoff of 520 eV and a $k$-grid of $2000$ $k$-points per reciprocal atom (corresponding to a $\Gamma$-centered grid of $10\times10\times10$ for the 2-atom Germanium primitive cell). The alloy structures are initialized from the Germanium (diamond-structure) primitive cell. Final structures are obtained by relaxing the atomic positions and lattice constants until the norm of the forces between the ions is less than $10^{-3}$ eV/\AA. Electronic convergence was achieved when the total energy difference between electronic steps reached $10^{-4}$ eV. The chosen \gesn configurations structures were further relaxed using the the LDA pseudopotentials (Ge\_d\_GW and Sn\_GW) using tighter energy differences of $10^{-8}$ and force convergence criterion of $10^{-4}$ eV/\AA relaxations in accordance with our benchmarking calculations. Further phonon and electronic structure calculations were performed using these structures and pseudopotentials. 

Phonon calculations were computed using the finite-differences scheme applied to supercells of at least 64 atoms, and Phonopy was used for post-processing\cite{phonopy}. Here, electronic convergence was achieved when the total energy difference between electronic steps reached $10^{-7}$ eV, and a $\Gamma$-centered $k$-grid with spacing 0.19$\AA^{-1}$ was used. 

The quasiparticle (QP) energies were obtained by using many body perturbation theory within the G$_0$W$_0$ approximation for the self-energy operator\cite{shishkin2006implementation,shishkin2007self}, also using VASP. The basis set size for the response functions and screened Coulomb potential, $W$, was chosen to include all plane waves up to an energy cutoff of 150 eV. For the frequency integral in the calculation of self-energy we used 75 frequency points. To obtain the QP bandstructure we used the interpolation formalism implemented in WANNIER90 package.\cite{mostofi2008wannier90}. DFT calculations to determine the precursor Kohn-Sham wavefunctions were performed with a cutoff energy for the plane wave basis at 600 eV and a $k$-grid density of 50 \AA$^{-3}$. All calculations were performed with spin-orbit coupling turned on except for the initial relaxations for the fitting of the cluster expansion. The ratio of unoccupied bands with respect to occupied bands included in the G$_0$W$_0$ calculation for elemental Ge and Sn was 4:1. Later, for better convergence, the ratio was upped to 7:1 for Sn. For the alloy calculations, the ratios for various Sn fractions are provided in Supplementary Figure S5.

The unfolded bandstructures of the alloys are determined by evaluating the spectral weights of the overlap between the Wannier interpolated eigenfunctions of the supercells, with the primitive cell Wannier basis. The detailed description of the unfolding method can be found in Supplementary section II.

\subsection{Determination of Alloy Structures}
We employed the cluster expansion methodology as implemented in the Alloy Theoretic Automated Toolkit (ATAT)\cite{avdw:atat,avdw:atat2,avdw:maps,avdw:emc2,avdw:mcsqs} to predict the ground state structures of \gesn alloys and compute their total energies. In the cluster expansion formalism, the energy of a system can be written as

\begin{center}
\begin{equation}
\begin{split}
  E(\sigma) = J_0 + \sum_i J_i \hat {S_i} (\sigma) + \sum_{j < i} J_{ij} \hat {S_i} (\sigma) \hat{S_j} (\sigma) \\ 
  + \sum_{k < j < i} J_{ijk} \hat {S_i} (\sigma) \hat{S_j} (\sigma) \hat{S_k} (\sigma) + ... 
\end{split}
\label{eq:ce}
\end{equation}
\end{center}

 where $J_i$, $J_{ij}$, and $J_{ijk}$ refer to the cluster expansion (CE) coefficients for the clusters consisting of one, two, and three atoms, respectively. The value of $\hat{S_i} (\sigma)$ changes if the sites are occupied by Ge or Sn atoms\cite{Wrobel2015}. Together with the constant $J_0$, these CE coefficients were determined from DFT energies of 200 different relaxed \gesn compounds. 64 clusters up to quadruplets were used, the number of atoms was unrestricted, and the diamond structure lattice was used to generate the alloy structures. We obtained a cross-validation (CV) score, which is a measure of the difference between the CE and DFT energies, of $1.51$ meV/atom. The CV score is defined as

\begin{equation} \label{eq:cv}
  (CV)^{2} = \frac{\sum_{i=1}^{n} (E_{i} - \hat{E}_{(i)})^{2}}{n}
\end{equation}
where $E_{i}$ is the DFT calculated energy (per atom) of structure $i$, $\hat{E}_{(i)}$ is the CE predicted energy of the structure, and $n$ is the number of structures included in the fit.

\section{Results and Discussion}
%

\subsection{Elemental Benchmarking}\label{sec:elemental_benchmarking}
Previous studies have demonstrated that the band gap and electronic properties of Ge are highly sensitive to its lattice constant.\cite{Smith2012} Coupled with the fact that Sn is a metal with zero gap, \gesn band gaps are expected to be quite small ($\leq 0.7$ eV\cite{Xu2019}). As a result, extreme precision in the computed lattice constants of elemental Ge and Sn is required to accurately predict the electronic properties of \gesnn. Therefore, we performed an extensive benchmarking of lattice constants of both Ge and Sn using a variety of PBE pseudopotentials (PPS) supplied with VASP\cite{Kresse1,Kresse2,Kresse3,Kresse4,Kresse5}, including both the local density approximation (LDA) and the generalized gradient approximation (GGA). The computed lattice constants, as well as their relative deviation from their experimental values ($\Delta_{\text{exp}}$) are tabulated in \autoref{tab:lattice_constant_screening}.

In general, the GGA (LDA) exchange-correlation functional is well-known to overestimate (underestimate) the lattice constants for a large range of elements. This is due to the well-known overbinding problem inherent to LDA, for which GGA tends to overcorrect\cite{vandeWalle1999} with respect to the experimental reference values. We also observe this trend clearly for Ge, since GGA PPS overestimate the lattice constant by up to $\sim 2.2\%$ while LDA PPS underestimates by as much as $\sim 1.3\%$. Additionally, we find that the inclusion of semicore electrons lowers the predicted lattice constant, with \_sv PPS giving the lowest predicted lattice constant and the PPS that excludes semicore electrons giving the highest. 

\begin{table}[h!]
    \centering
    \begin{tabular}{|c|c|c|c|c|}
        \hline
        PPS & $a$ (\AA) & $\Delta_{\text{exp}}$ (\%) & E$_g^{\Gamma}$ (eV)& E$_g^{L}$ (eV)\\
        \cline{4-5}
        &&& \multicolumn{2}{|c|}{N$_\text{unocc}$ = 4$\times$N$_\text{nocc}$}\\
        \hline 
        GGA-Ge & 5.783 & +2.209 & - &-\\
        GGA-Ge\_GW & 5.783 & +2.209 &0.20 & 0.24 \\
        GGA-Ge\_d\_GW & 5.740 & +1.449 &0.42& 0.41 \\
        LDA-Ge\_GW & 5.644 & -0.247&0.85&0.43\\
        LDA-Ge\_d\_GW & 5.628 & -0.530&0.93&0.57\\
        LDA-Ge\_sv\_GW & 5.584 & -1.307&1.32&0.85\\
        Exp-Ge & 5.658\cite{Dismukes1964, Baker1975} & - & 0.765\cite{Zanatta2019revisiting} & 0.653\cite{Zanatta2019revisiting} \\
        & & & & 0.648\cite{Collings1980} \\
        \hline
        GGA-Sn & 6.653 & +2.622 & - & -\\
        GGA-Sn\_d\_GW & 6.652 & +2.606 & 0.00&-0.17\\
        GGA-Sn\_sv\_GW & 6.535 & +0.802 & 0.00&-0.03\\
        LDA-Sn\_GW  & 6.475 &  -0.123& 0.00&0.00\\
        LDA-Sn\_d\_GW & 6.471 & -0.185& 0.00&-0.04\\
        LDA-Sn\_sv\_GW & 6.391 & -1.419 & 0.00&+0.07\\
        Exp-Sn & 6.483\cite{Price1971},  & - & 0.00\cite{Wagner1971free, Carrasco2018} & 0.082\cite{Wagner1971free, Carrasco2018} \\ 
        &6.489\cite{Thewlis1954}&&& \\
        \hline
    \end{tabular}
    \caption{Lattice constants and their deviations from experiment, along with G$_0$W$_0$-calculated band gaps for Ge and Sn obtained using various GGA and LDA pseudopotentials available via VASP. The G$_0$W$_0$ band gaps were computed using four times as many unoccupied bands as occupied bands.}
    \label{tab:lattice_constant_screening}
\end{table}

\begin{figure}
    \centering
    \includegraphics[width=3.33 in]{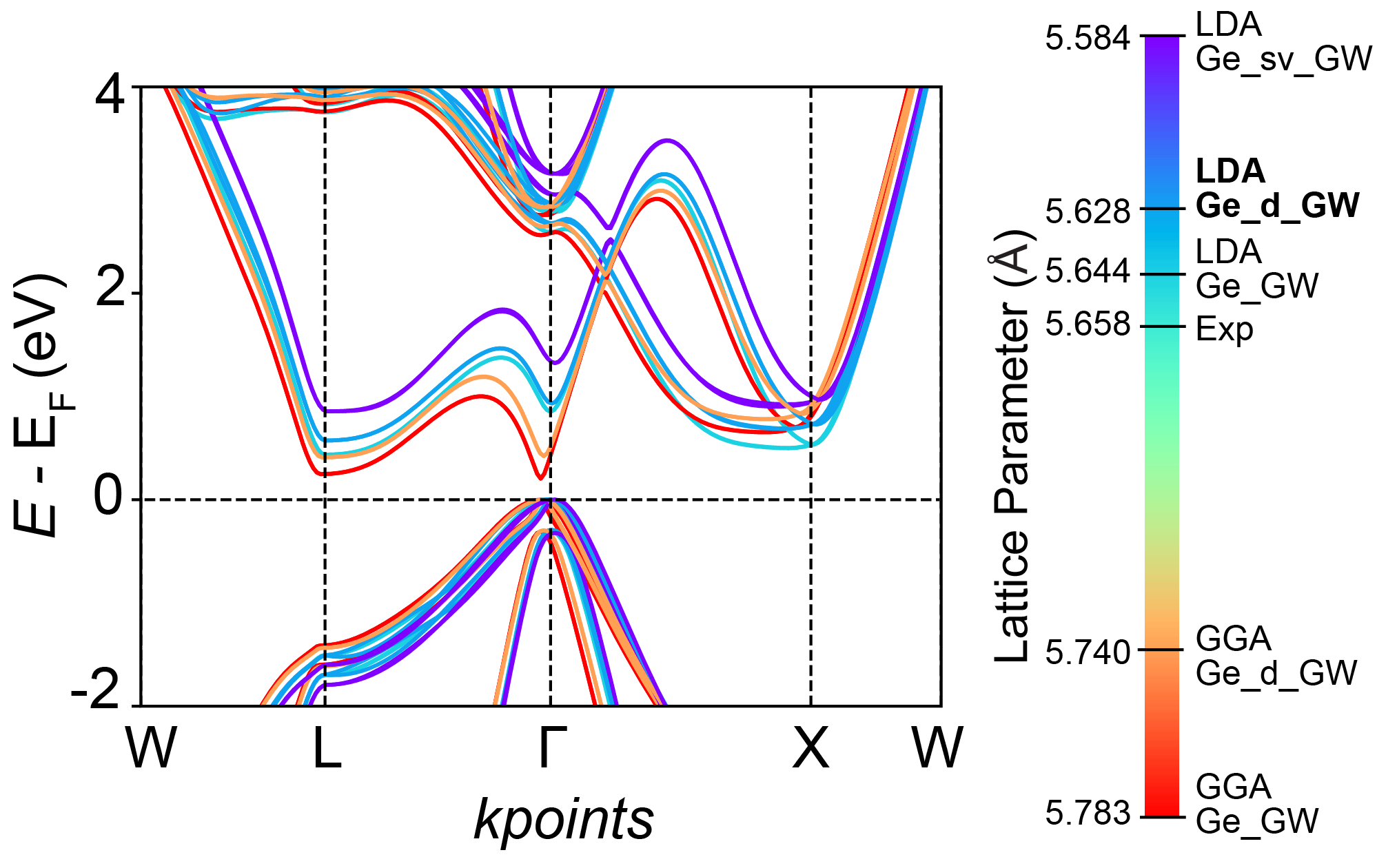}
    \caption{Ge bandstructure computed using all available VASP LDA and PBE PPS. The colorbar shows the corresponding lattice constants and PPS labels. The experimental lattice constant from Ref. ~\onlinecite{Dismukes1964,Baker1975} is indicated, as well as the selected Ge PPS in bold.}
    \label{fig:Ge_benchmarking}
\end{figure}

In addition to obtaining accurate lattice constants, it is essential to benchmark the electronic structure of elemental Ge and Sn to reliably predict the electronic properties of \gesnn. Accordingly, we examine the dependence of band structures for elemental Ge and Sn on the choice of $GW$-compatible GGA and LDA PBE-based pseudopotentials supplied with VASP\cite{Kresse3, Kresse4, Kresse5}. It is also important to note that owing to the presence of high angular momentum orbitals in Ge and Sn, there is enhanced spin-orbit coupling resulting in a split-off valence band. We thus performed spin-orbit coupled calculations in order to obtain accurate bandstructures. Our computed bandgaps are reported in \autoref{tab:lattice_constant_screening}, while all the bandstructures for the various PPS of Ge and Sn are shown in \autoref{fig:Ge_benchmarking}(a) and supplementary figure S1, respectively.

\begin{figure}
    \centering
    \includegraphics[width=3.33 in]{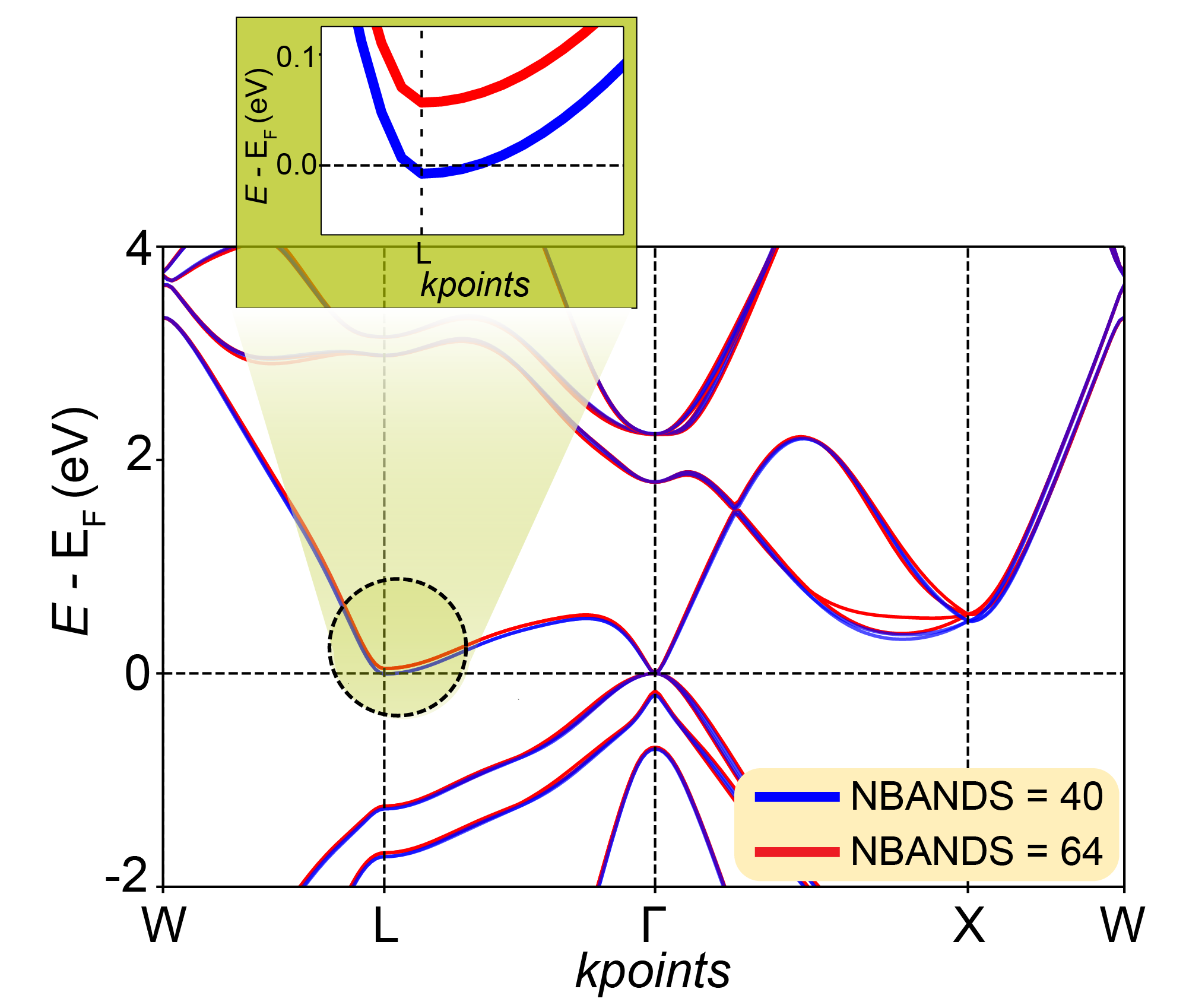}
    \caption{Sn bandstructure computed using the LDA Sn\_GW PPS with 8 occupied bands for 2 different values of unoccupied bands, 40 and 64. The inset shows that the eigenvalue at L $k$-points rises above the Fermi level when the total number of bands in the calculation is increased from 40 to 64.}
    \label{fig:Sn_benchmarking}
\end{figure}

\begin{figure}
    \centering
    \includegraphics[width=3.33 in]{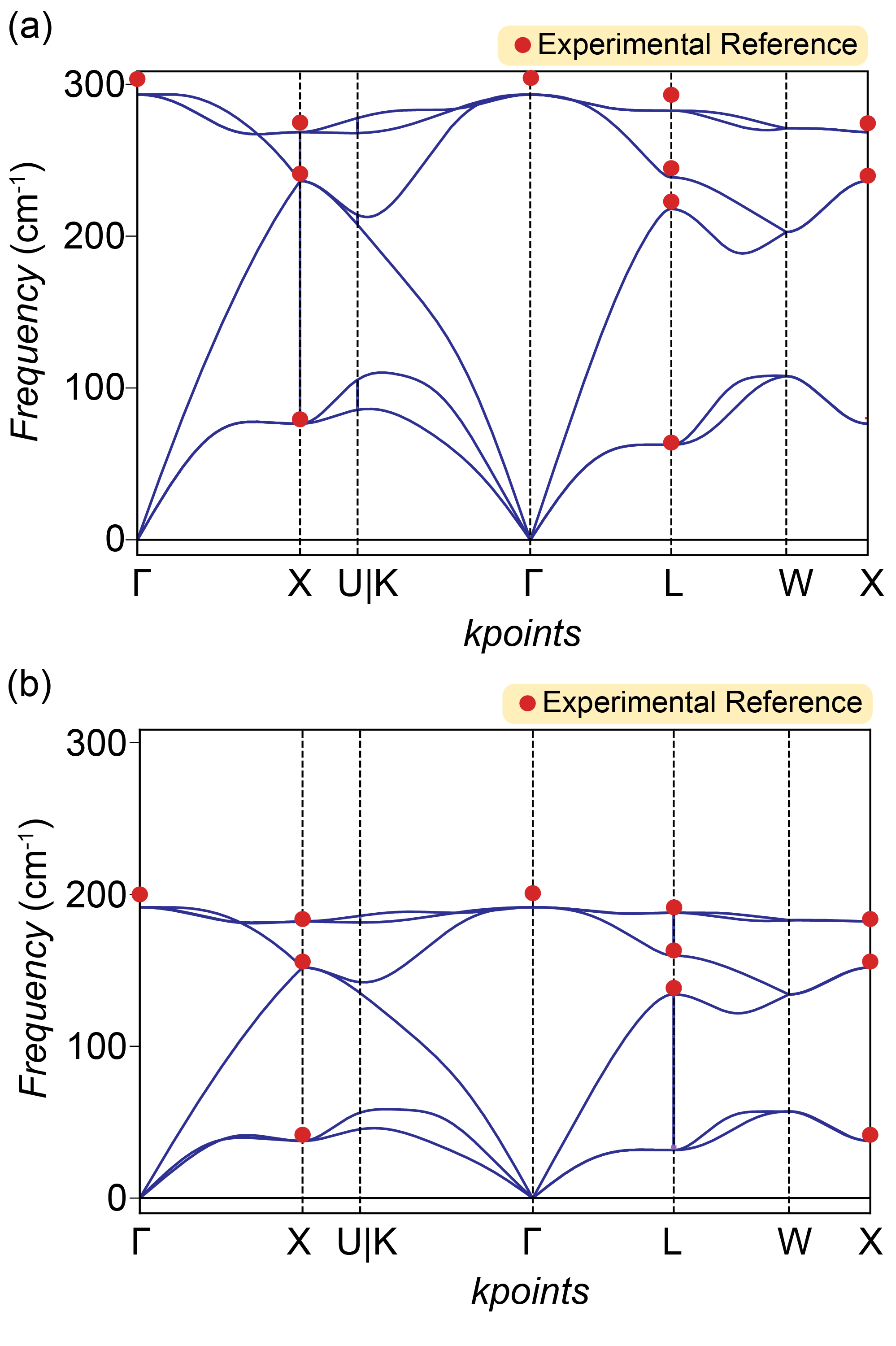}
    \caption{(a) Shows the computed phonon spectra of Ge, where red circles represent experimental measurements from Ref.~\onlinecite{Nilsson1972}, (b) shows the computed phonon spectrum for Sn with experimental measurements from Ref.~\onlinecite{Price1971} as red circles.}
    \label{fig:phonon-benchmarking}
\end{figure}

As shown in \autoref{fig:Ge_benchmarking}, the GGA pseudopotentials for Ge, in addition to yielding larger lattice constants, systematically underestimate the band gap. Furthermore, the GGA\_GW pseudopotential incorrectly predicts Ge to be a direct-gap semiconductor. In contrast, the LDA-based pseudopotentials not only produce more elevated bandgap values but also correctly capture the relative ordering of eigenvalues at the relevant high-symmetry $k$-points. Our findings are consistent with previous studies showing that LDA pseudopotentials provide a more accurate description of the band ordering in Ge \cite{Smith2012}. This improvement can be attributed to the reduced delocalization error in LDA relative to GGA functionals \cite{MoriSanchez2008}. As the conduction band at the L point in Ge is more dispersive than at $\Gamma$, GGA PPS spuriously lowers the L-point eigenvalue. Combined with the extremely small energy separations between the $\Gamma - \Gamma$, $\Gamma - \mathrm{L}$, and $\Gamma - \mathrm{X}$ transitions in Ge, GGA PPS lead to incorrect ordering. Based on the Ge band structures, we select the LDA Ge\_d\_GW pseudopotential for the subsequent alloy analysis. We select this over the LDA Ge\_GW variant because it provides a more accurate description of the bandgap, even though the latter yields slightly better agreement with the experimental lattice constant. The explicit inclusion of the semicore $3d$ states is particularly important for Ge, where spin–orbit coupling plays a significant role in determining the electronic structure \cite{Polak2017}. Treating the $3d$ states as core states underestimates their contribution to polarizability and screening, since these states exhibit significant correlation effects.

For Sn, in contrast to Ge, explicitly treating the 4d states as valence is not necessary. Due to its higher nuclear charge, these states show minimal correlation effects. It is therefore sufficient to include only the 5s and 5p states as valence. As shown in supplementary figure S1, variations in the computed electronic structure with respect to different PPS are minor, with all of them predicting metallic character, reflecting the weak influence of the 4d states. For computational tractability, we thus select the LDA Sn\_GW PPS for alloy analysis. However, as can be seen from \autoref{tab:lattice_constant_screening} and supplementary figure S1, where the G$_0$W$_0$ bandgaps are computed with 4 times as many unoccupied bands compared to occupied, the delocalization error for the Sn band structures at the L-point still persists both for LDA and GGA PPS, where the LUMO at the $L$ point dips below the Fermi level. As illustrated in figure \ref{fig:Sn_benchmarking}, this error is rectified for the LDA Sn-GW pseudopotential when the number of unoccupied bands in the G$_0$W$_0$ calculation is increased from four times the number of occupied bands to seven times the number of occupied bands. This corresponds to an increase in the total number of bands in the calculation from 40 to 64. With this correction, the LUMO at the L point rises $0.07$ eV above the Fermi level in line with the experimental value of $E^L_\Gamma \sim 0.08$ eV\cite{Wagner1971free, Carrasco2018}. A significantly larger number of unoccupied bands is required for Sn compared to Ge, as the 5s and 5p states are more relativistic than the 4s and 4p states, facilitating easier scattering into continuum-like states. Thus, increasing the number of unoccupied bands improves the treatment of high-energy excitations, thereby greatly improving the description of the band gap.


In summary, for good agreement with experimental values, we have chosen the Ge\_d\_GW LDA PPS, which has $\Delta a_{\text{exp}}$ = -0.530\%. Even though the lattice constant determined using Ge\_GW LDA PPS shows a lower deviation ($\Delta a_{\text{exp}}$ = -0.247\%), we still opt for the Ge\_d\_GW LDA PPS because it is optimized for $GW$ methods and includes semicore $d$ electrons. Similarly, for Sn, we have chosen the Sn\_GW LDA PPS for its excellent prediction of the lattice constant ($\Delta_{\text{exp}}$ = -0.123\%) and its optimized $GW$ performance, which accurately predicts the semi-metal bandstructure.


We also computed the phonon spectra of Ge and Sn to verify that the pseudopotentials selected based on the lattice parameters and the electronic structure accurately describe the vibrational properties and dynamical stability of Ge and Sn. The phonon dispersions of Ge and Sn are shown in \autoref{fig:phonon-benchmarking}(a) and (b), respectively. The calculated phonon frequencies along the high-symmetry directions agree closely with the experimental measurements, shown as red circles in \autoref{fig:phonon-benchmarking}, with deviations not exceeding 3.5

\subsection{\gesn Alloys}

\subsubsection{Formation energies as function of Sn Fraction}\label{sec:formation_energies}

Using the cluster expansion formalism, 200 unique \gesn configurations were generated, and their free energies were calculated using DFT. The formation energy $E_f$ for each structure is calculated as follows:
\begin{equation}\label{eq:formation_energy}
    E_f (x) = E_{\mathrm{total}} - xE_{\mathrm{Sn}} - (1-x)E_{\mathrm{Ge}},
\end{equation}
where $E_f(x)$ is the formation energy, $E_\mathrm{total}$ is the total free energy of the alloy, $E_{\mathrm{Sn}}$ is the free energy of $\alpha$-Sn, $E_{\mathrm{Ge}}$ is the free energy of Ge, and $x$ is the concentration of Sn in the structure which varies from 0 to 1.

\autoref{fig:lp_formation_energy}a shows the $E_f$ calculated by DFT (black circles) and by the CE fit (filled blue circles) for each of the 200 relaxed \gesn configurations. An additional 158 configurational energies were predicted by the CE; however, their predicted $E_f$ were higher than the DFT relaxed ground state configurations and thus were not considered in this study. The predictive accuracy of the CE model relative to the DFT reference data is quantified by the CV score (\autoref{eq:cv}). We obtain a low value of 1.51 meV/atom, which demonstrates that the CE Hamiltonian reproduces the DFT formation energies for \gesn configurations with excellent accuracy. This CV score is much lower than many previous CE studies, which have reported CV scores of 12-68 meV/atom\cite{Burton2006, Ghosh2008, Wrobel2015, Milne2023}.

Notably, all \gesn alloys exhibit positive $E_f$ values, ranging between 17 and 100 meV/atom, indicating that \gesn alloys are not expected to spontaneously form at 0 K. This behavior is expected since there is a substantial lattice mismatch of approximately $15\%$ between Ge and Sn, despite their common tetrahedrally coordinated, covalently bonded crystal structure. Thus, the experimental realization of high-$x$ \gesnn without phase separation requires specialized synthesis approaches, such as low-temperature growth.\cite{Doherty2020} Currently, pure \gesn has been grown on Ge templates for $x \leq 0.33$\cite{Xu2019}, requiring temperatures in excess of 200\,$^{\circ}$C. 

\autoref{fig:lp_formation_energy}(a) shows the lowest $E_f$, that is, the ground state structures, which are the thermodynamically most stable configurations. These 17 ground-state \gesn structures are shown as red circles in \autoref{fig:lp_formation_energy}(a). Their formation energies are relatively low, ranging from 17 to 40~meV/atom, and are comparable in magnitude to experimentally well-studied and commercially used alloy systems such as wurtzite Al$_x$Ga$_{1-x}$N.\cite{Kyrtsos2019}. It is noteworthy that there is substantial variation in $E_f$ among configurations for a fixed composition, which highlights the strong dependence of alloy stability on atomic arrangement.

We also observe distinct local minima in the formation-energy landscape at $x=0.25$, $0.375$, $0.5$, $0.667$, and $0.75$, indicating the presence of metastable \gesn phases. Because the phases at neighboring compositions have higher formation energies, decomposition into them is energetically unfavorable. These metastable phases may therefore be stabilized during growth and retained upon cooling to room temperature, making them promising targets for experimental synthesis.


Using our identified ground-state \gesn configurations, we next identify the lattice constants to build a complete picture of how Sn content affects the \gesn structural properties.

\subsubsection{Lattice constants}

\begin{center}
\begin{figure*}
 \includegraphics[width=6.67in]{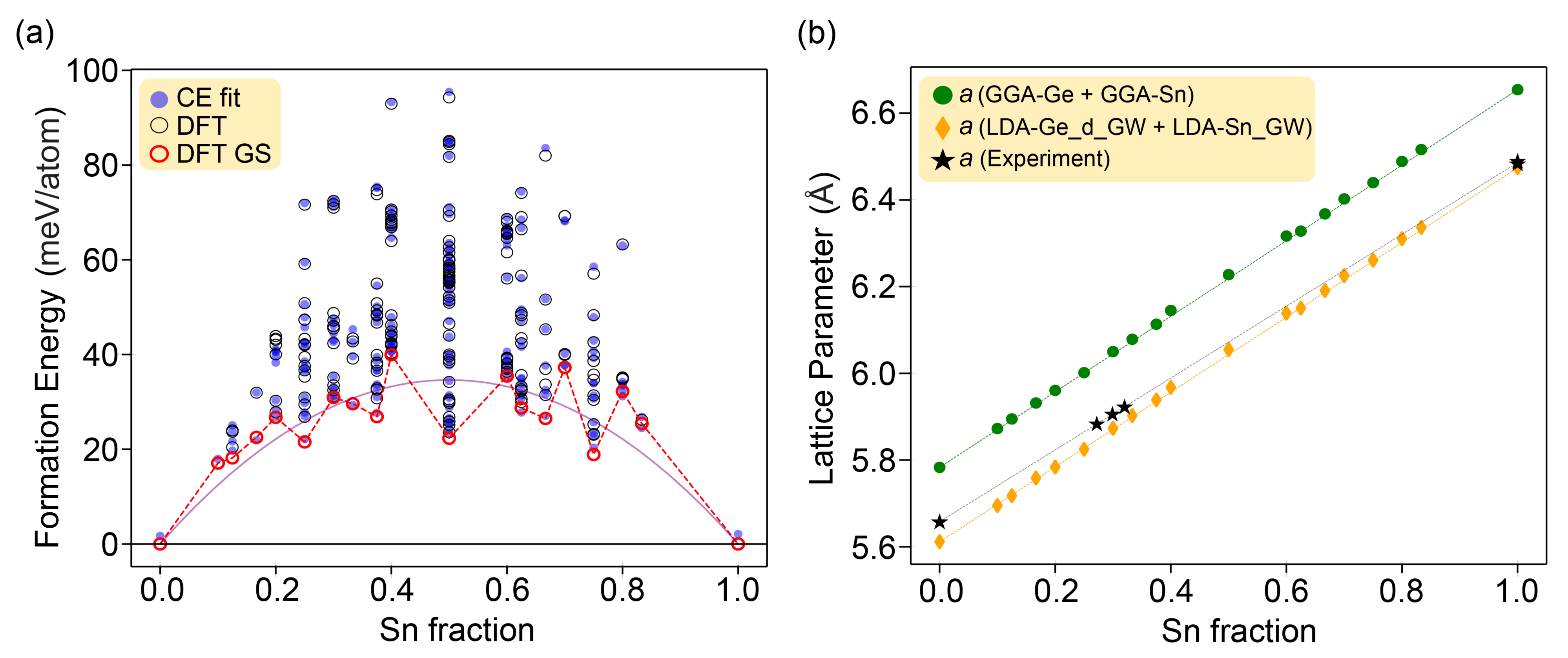}
 \caption{a) shows the formation energies of each structure used for fitting of the cluster expansion formalism. Black hollow circles indicate the DFT computed energies and blue circles indicate the formation energy calculated by the CE fit. Red hollow circles indicate the lowest formation energy ground state configurations at each Sn fraction $x$, with a red dotted line used to guide the eye. The solid purple line indicates a parabolic fit to the red circles with the endpoints fixed, demonstrating the 'concave hull' for the \gesn system. (b) Compares the computed \gesn lattice constants with experimental values. Green circles show structures relaxed using the standard, non GW compliant GGA pseudopotentials (labeled GGA-Ge and GGA-Sn in \autoref{tab:lattice_constant_screening}), while yellow diamonds show the relaxed lattice constants using the LDA-Ge\_d\_GW and LDA-Sn\_GW PPS respectively. Black stars indicate experimental measurements of Ge, Sn, and \gesnn\cite{Dismukes1964, Baker1975, Xu2019}. Green, yellow, and black lines indicate linear fits to the data for GGA, LDA, and experimental lattice constants, respectively. }
 \label{fig:lp_formation_energy}
\end{figure*}
\end{center}


\autoref{fig:lp_formation_energy}(b) compares the computed lattice constants with experimentally measured values from the literature. The figure shows that the GGA PPS (Ge and Sn in \autoref{tab:lattice_constant_screening}) significantly overestimate the lattice constants in elemental Ge and Sn. Our choice of LDA PPS (Ge\_d\_GW and Sn\_GW), discussed in \autoref{sec:elemental_benchmarking}, result in a slight lattice constant underestimation for Ge ($-0.5\%$) while the Sn lattice constant is nearly identical to its experimental value ($-0.1\%$). The small differences between the LDA calculated and experimental values may be partly due to thermal expansion, since experimentally grown films are performed at finite temperatures, and thus are expected to show higher lattice constants than DFT calculations, which are performed at 0 K. Linear fits to the lattice constants show that in all cases, we observe almost no bowing and a strong adherence to the linear Vegard's law. The \gesn lattice constants computed with LDA-Ge\_d\_GW and LDA-Sn\_GW vary linearly between 5.628 and 6.475 \AA, in excellent agreement with experimental measurements of \gesn films\cite{Xu2019}. 

The lack of or very small bowing has been shown in previous studies\cite{Huang2015, Polak2017} of \gesn random alloys, although it is important to note that the considered structures are not random and are instead the minimum energy configurations for each $x$ predicted by the CE, described in\autoref{sec:formation_energies}. Comparing all of the CE predicted configurations, we find that lower $E_f$ configurations show lower lattice constant bowing than configurations with higher formation energy. Experimental measurements of the lattice constant in \gesnn\cite{Xu2019} corroborate our findings, showing almost no bowing (see \autoref{fig:lp_formation_energy}a). This lack of bowing can perhaps be attributed to the covalent tetrahedral bonds of both Ge and Sn, since very small bowing has also been observed in the related group-IV Si$_x$Ge$_{1-x}$ system\cite{deGironcoli1991, deSalvador2000}. 

\subsubsection{Phonon spectra and GW Predicted Electronic Structure}\label{sec:phonon}
To determine the dynamical stability of the ground-state alloy configurations, we computed their phonon spectra. As described in \autoref{sec:methods}, the calculated phonon dispersions of elemental Ge and Sn are in excellent agreement with the available experimental measurements\cite{Nilsson1972,Price1971}, see \autoref{fig:phonon-benchmarking}(a) and (b). The accurate description of the lattice dynamics for Ge and Sn indicates that the approach is reasonably suitable for describing the \gesn{} alloys. The phonon spectra and element-resolved phonon densities of states of all the alloys are provided in Figures S2 and S3 respectively of the Supplementary Information. None of the calculated spectra contains imaginary modes, confirming the dynamical stability of the ground-state configurations across the full composition range, $x=0$--$1$.

\begin{figure*}
    \centering
    \includegraphics[width=6.67 in]{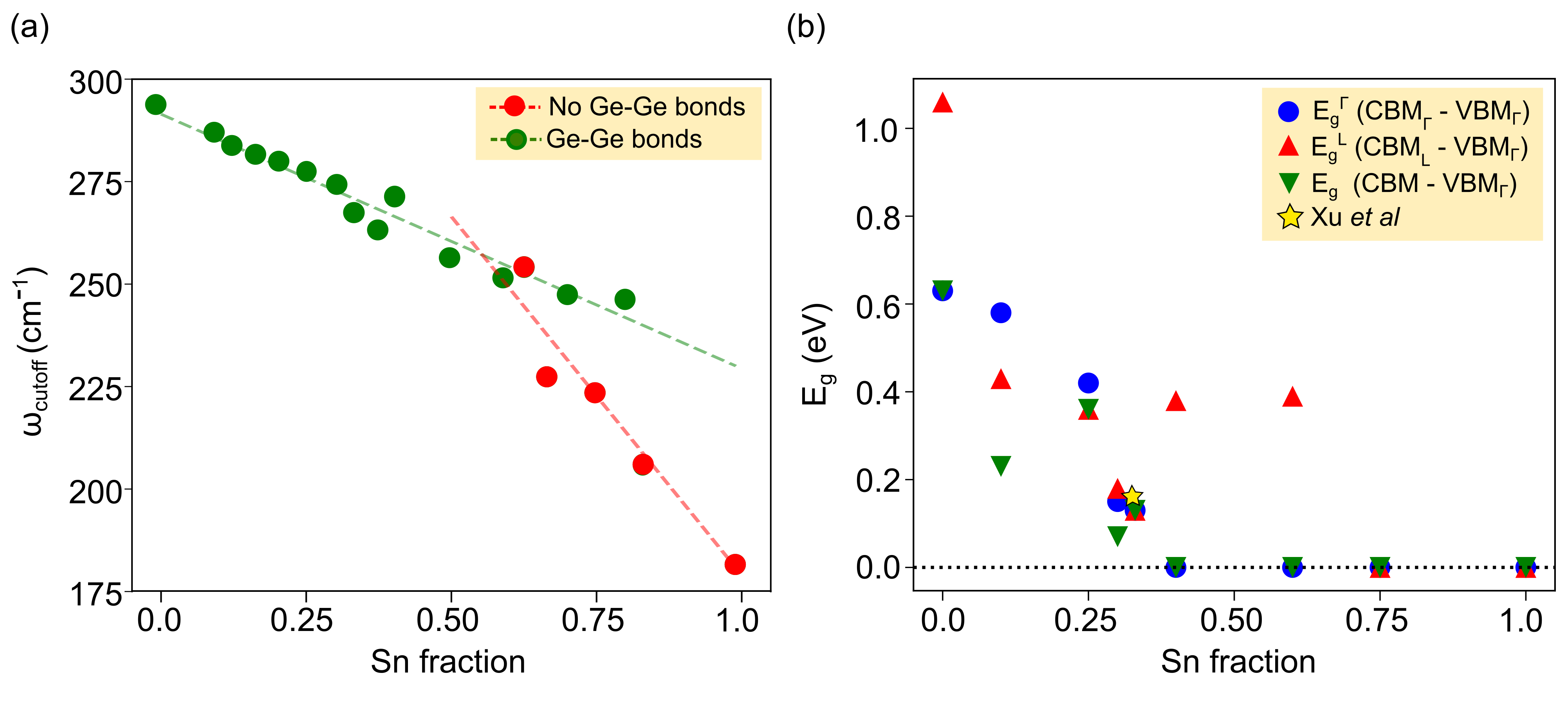}
    \caption{(a) Shows the phonon cutoff frequencies for the \gesn ground state structures at varying concentrations. The points in green indicate structures with at least one Ge-Ge first nearest neighbor bond, while those in red indicate ones with no Ge-Ge first nearest neighbor bond. (b) shows the G$_0$W$_0$ computed direct gap at $\Gamma$ ($E_g^\Gamma$), the indirect gap at $L$ ($E_g^L$) and overall band gap ($E_g$) for the ground state structures at varying Sn concentrations in \gesnn. The star indicates the observed 0.15 eV gap at 32\% Sn from Xu \textit{et al}\cite{Xu2019} }
    \label{fig:alloy-phononelectron}
\end{figure*}

The phonon cutoff frequencies ($\omega_\mathrm{cutoff}=\omega_\mathrm{max}$) of the ground-state alloy configurations are shown in \autoref{fig:alloy-phononelectron}(a). We can see that the phonon cutoff frequencies for low to moderate $x$ obey a linear trend ($\omega_{\text{cutoff}} = -57x + 292 \ \text{cm}^{-1}$) which decreases with increasing Sn-fraction $x$. Since increasing $x$ increases the lattice constant, a softening of the phonon modes can be intuitively expected, while the substitution of Ge for Sn should not dramatically change the bonding due to their equivalent valencies. We find phonon cutoff frequencies due to Ge-Ge bonding are near 300 cm$^{-1}$ for low-$x$ structures, as observed experimentally \cite{Nilsson1972, Bouthillier2020, Corley2023, Corley2024}. Additionally, the emergence of a Ge-Sn bonding-related peak near $260$ cm$^{-1}$ can be observed in the DOS for low-$x$ structures (see Figure S3 in the Supplementary Information), similar to experimentally observed Raman shifts\cite{Bouthillier2020, Corley2023, Corley2024}. However, the Sn-Sn peaks, expected near 188 cm$^{-1}$\cite{Bouthillier2020}, do not emerge until the Sn fraction exceeds $x = 0.600$ due to the lack of Sn-Sn bonds in $x \leq 0.600$ structures.

Interestingly, the linear trend is observed to change for high $x$ structures $x\geq 0.600$. Upon analysis of the element-resolved phonon densities of states as well as visual inspection of the bonding in the ground-state configurations, we find that the sharp decrease in phonon cutoff frequency can be attributed to a reduction in Ge-Ge bonds. Structures without Ge-Ge bonds display dramatically reduced phonon cutoff frequencies, shown as red circles in {fig:alloy-phononelectron}(a), from Ge-Sn bonds (or Sn-Sn in the case of Sn). These instead follow a more sharply decreasing linear trend ($\omega_\mathrm{cutoff} = -160x + 349\ \mathrm{cm^{-1}}$). Interestingly, this difference in linear trends has also been observed experimentally\cite{Bouthillier2020}. As a result, the observed phonon cutoff frequencies and their $x$-dependent trends within a Ge$_{1-x}$Sn$_x$ sample will strongly depend on the proportion of Ge-Ge bonding in the system\cite{Corley2023, Bouthillier2020}. This difference could provide a novel mechanism for experimentally tuning the thermal properties such as the lattice thermal conductivity.



The evolution of the band gap in GeSn has been extensively debated in the literature, based on both theoretical predictions and experimental observations. Owing to the indirect (direct) nature of the band gap in elemental Ge (Sn), GeSn alloys are expected to undergo a crossover from an indirect to a direct band gap with increasing Sn concentration. 
The relationship between the bandgap and the Sn-fraction $x$ has been shown to be nonlinear. In fact, studies have shown that the dependence of the bandgap on $x$ is closer to being quadratic with some outliers \cite{Polak2017}.

Experimentally, this indirect-to-direct transition is observed at approximately 7\% Sn\cite{Chen2011, Grzybowski2012, Jiang2014, Onufrijevs2020}. Upon further increasing the Sn content, several studies predict a subsequent closure of the direct band gap, with reported critical Sn concentrations ranging from 18\%-28\%\cite{Moontragoon2007, Huang2015, Freitas2016, Polak2017, ODonnell2021}. However, recent experiments that have achieved synthesis of high Sn concentration in \gesn alloys have indicated a finite direct gap of 0.15 eV for 32\% Sn\cite{Xu2019}. 

 Limited by computational tractability, we computed the G$_0$W$_0$ QP energies of the ground states of seven \gesn alloys, $x = 0.10, 0.25, 0.30, 0.33, 0.40, 0.60, 0.75$. Our predicted direct gap at $\Gamma$, $E_g^\Gamma$, the indirect gap at $L$, $E_g^L$, and overall band gap, $E_g$, is shown in \autoref{fig:alloy-phononelectron}(b). These alloy bandstructures are unfolded onto a primitive lattice with the same lattice symmetry as elemental Ge and $\alpha$-Sn, but with modified lattice parameters. The individual unfolded bandstructures for all these compositions can be found in supplementary figure S4. 

Interestingly, our analysis reveals that while the VBM always lies at the $\Gamma$ $k$-vector, the CBM, and in turn, the indirect gap of the alloys is highly dependent on the atomic arrangements of the alloys. In fact, the CBM for 10\%, 30\% and 60\% Sn concentrations lies between the high-symmetry $k$-points. Although the number of configurations sampled is insufficient for a comprehensive statistical fitting, our results show close agreement with available experimental data. 

\subsection{Anomalous finite gap at increased Sn\%}
Notably, we recover a finite direct band gap of 0.13 eV at 33\% Sn concentration, in excellent agreement with experimental reports that point to an anomalous and delayed onset of the semiconductor–metal transition in \gesn alloys.\cite{Xu2019, Hunter2023}

\begin{figure*}
    \centering
    \includegraphics[width=6.67 in]{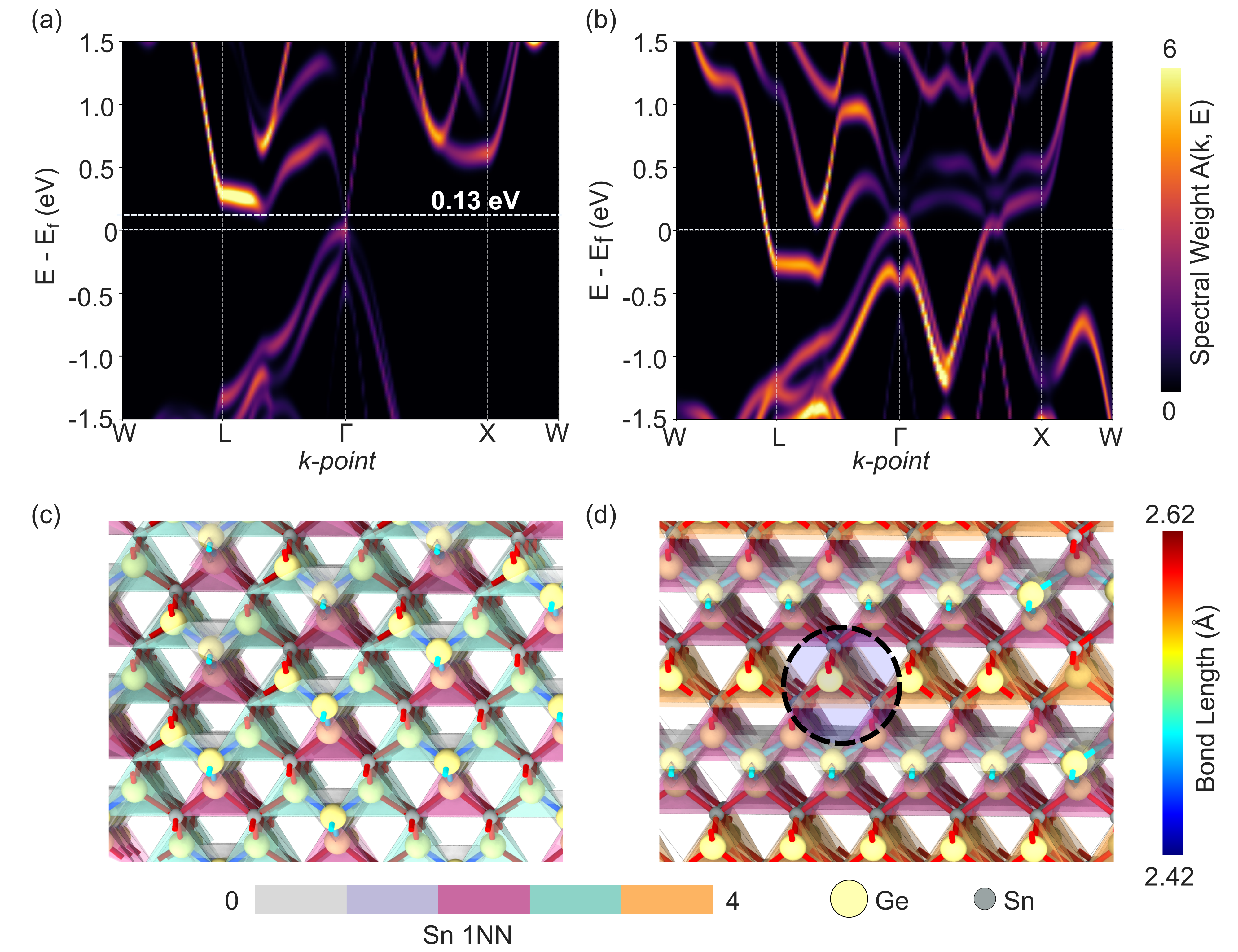}
    \caption{(a) and (b) Show the unfolded bandstructure of the 33\% Sn unfolded alloy band structure for the ground state with a finite bandgap and another structure with zero gap, respectively. (c) and (d) Show the atomic arrangement of these structures with Ge-centered tetrahedra indicated. The tetrahedra color indicates the number of Sn first nearest neighbor (1NN) for the corresponding central Ge atom. The colorbar indicates the 1NN bond lengths. The circle in (d) highlights a Ge tetrahedra in structure 2 with all 4 Sn 1NN, which is absent in structure 1.}
    \label{fig:333-bands}
\end{figure*}

To further elucidate the origin of this behavior, we additionally examine a second SQS configuration at 33\% Sn whose formation energy is higher than that of the ground-state structure by 0.95 meV/atom. In contrast to the ground-state configuration, this higher-energy structure exhibits a vanishing band gap, see \autoref{fig:333-bands}(b).
To understand this difference, we analyzed the local bonding environments of the two structures, as shown in \autoref{fig:333-bands}(c-d). A comparison of the tetrahedrally coordinated Ge sublattices reveals that the ground-state structure contains a larger fraction of Ge–Ge bonds with lengths comparable to those in elemental Ge. In contrast, the higher-energy structure exhibits systematically elongated Ge–Ge bonds relative to elemental Ge. In tetrahedral coordinated structures such as Ge, Sn or the binary alloy \gesn, the band gap is governed by the hybridized $sp^3$ orbitals between nearest neighbours. The hybridization of the $s$ and $p$ atomic orbitals give rise to bonding and antibonding pairs where the valence bands comprises of the lower energy bonding states while the higher energy antibonding states make up the conduction bands. The bonding-antibonding energy splitting is governed by the covalent overlap between nearest neighbours. As the intersite hopping parameter falls with the nearest neighbour bond distance $d$ as $d^{-2}$, shorter bonds lead to a higher bonding-antibonding split which causes the conduction band to move up in energy. 
This explains why Ge (d $\sim$ 2.46$\AA$) has a finite band gap compared to $\alpha$-Sn (d $\sim$ 2.80$\AA$). 
This rationale also extends to \gesn. Notice that in the 33\% Sn ground state structure (\autoref{fig:333-bands}(c)), all Ge atoms have a maximum of 3 Sn 1NN, as indicated by the bonding tetrahedra. This implies that for all Ge atoms, there always exists at least one Ge-Ge NN bond that can relax to a lower bond length close to elemental Ge, in turn increasing the bonding-antibonding split and pushing the conduction band up. Contrastingly, in the 33\% Sn structure with a zero gap, there exists one Ge atom that lies at the center of a tetrahedron with all 4 Sn 1NNs (\autoref{fig:333-bands}(d)). For this Ge atom, there is no Ge 1NN, and thus all its 1NN bonds remain higher (d $\sim$ 2.6 $\AA$), reducing the bonding-antibonding split and lowering the conduction band. Finally, this effect is most evident at the $L$ point and not the $\Gamma$ point as the wavefunction character at the $\Gamma$ point is closer to covalent overlaps between spherical symmetrical $s$ like orbitals which feel the average covalent bond of all 4 nearest neighbours. In contrast, the wavefunction at the $L$ wave vector resembles bonding between more directional $p$ like orbitals and thus feels the most effect due to local bond length deviations.

These local structural differences naturally account for the presence of a finite gap in the ground-state configuration and its collapse in the higher-energy structure. Furthermore, our results provide insight into the experimental difficulty of stabilizing a finite-band-gap phase at high Sn concentrations. At 33\% Sn, we identify multiple SQS configurations whose formation energies differ by less than room-temperature thermal fluctuations (20 meV/atom). The majority of these nearly degenerate configurations most likely exhibit a vanishing band gap, which can be attributed to variations in the local arrangement of Ge atoms. This pronounced configurational degeneracy therefore favors the stabilization of alloy structures with metallic character, making the experimental realization of a finite-band-gap phase intrinsically challenging under equilibrium conditions.

\section{Conclusion}
In summary, the structural and electronic properties of \gesn alloys have been systematically investigated using first-principles techniques and many-body calculations under the $GW$ approximation. The cluster expansion formalism was used to search for the lowest formation energy configurations of \gesn alloys, i.e. the ground-state configurations from a set of 200 relaxed \gesn configurations. The formation energies are low, ranging between 17 and 40 meV/atom, and several local minima are found, at $x=0.25$, $0.375$, $0.5$, $0.667$, and $0.75$. Through in-depth analysis and benchmarking of a set of GGA and LDA PPS, we find that LDA PPS (Ge\_d\_GW and Sn\_GW) are best suited for describing both the lattice parameters, phonon bandstructures, and electronic bandstructures of \gesn alloys. The predicted lattice parameters for Ge and Sn are found to agree with experimental measurements within 0.53\% and 0.12\%, respectively. For the alloys, the lattice parameters do not bow with Sn-fraction $x$, in agreement with recent experimental measurements from Ref. \onlinecite{Xu2019}.

Phonon calculations using the finite-differences methods were employed to investigate the dynamical stability and phonon cutoff frequency behavior of the alloys. No imaginary modes for each ground-state \gesn configuration, implying dynamical stability across the entire $x=0-1$ range. The phonon cutoff frequencies are found to trend linearly with $x$, although alloy configurations without Ge-Ge bonds at high $x$ obey a different linear relationship, in agreement with previous experimental findings.

In addition, this choice of PPS combined with many-body $G_0W_0$ simulations is found to accurately predict the band ordering and bandgaps of Ge and $\alpha$-Sn alloys with respect to the extensive experimental literature. For Ge, the bandgaps at $\Gamma$ and $\mathrm{L}$ are found to be 0.93 eV and 0.57 eV respectively, while for Sn the bandgaps at $\Gamma$ and $\mathrm{L}$ are found to be 0.00 eV and 0.07 eV respectively. Quasiparticle energies under the $G_0 W_0$ approximation for eight other \gesn alloys were computed and both indirect and direct bandgaps analyzed. Importantly, we observe an elevated bandgap of 0.13 eV for the $x=0.33$ alloy in close agreement with recent anomalous experimental measurements of 0.15 eV for a $x\sim0.32$ \gesn alloy from Ref. \onlinecite{Xu2019}. This elevated bandgap is explained through analysis of the local bonding order, since a higher formation energy $x=0.33$ alloy configuration was found to display semimetallicity. Other configurations at $x=0.33$ lie within 20 meV/atom of the ground-state, explaining the intrinsic challenges associated with the observation of elevated bandgaps at $x \sim 0.33$ in this system. Thus, the semiconductor-metallic transition for this system is found to lie above $x=0.33$, in contradiction with previous theoretical studies\cite{Moontragoon2007, Huang2015, Freitas2016, Polak2017, ODonnell2021}, but in agreement with recent experimental findings\cite{Xu2019,Hunter2023}. 

In addition to explaining recent anomalous bandgap findings, these results provide systematic benchmarking of a set of GGA and LDA PPS for describing Ge, Sn, and \gesnn. Through in-depth connection between the local atomic structure and electronic properties of this system, we develop a framework for atomistic engineering of this system, particularly for novel optoelectronic device applications in the near-IR range.

\begin{acknowledgments}
We thank J. Men\'endez and A. Barraza-Valdez for helpful discussions. This work was supported in part by ULTRA, an Energy Frontier Research Center funded by the U.S. Department of Energy (DOE), Office of Science, Basic Energy Sciences (BES), under Award No. DESC0021230. This was also supported by National Science Foundation Award Number 2235447. This research used computing resources from the San Diego Supercomputer Center under the NSF-XSEDE and NSF-ACCESS Award No. DMR150006, and the Research Computing facility at Arizona State University. Work at the Molecular Foundry was supported by the Office of Science, Office of Basic Energy Sciences, of the U.S. Department of Energy under Contract No. DE-AC02-05CH11231. 
\end{acknowledgments}


\par


\section*{Data Availability Statement}
The data that support the findings of this study are available from the corresponding author upon reasonable request.

\bibliography{main}
\end{document}